\documentclass{article}
\usepackage[T1]{fontenc}
\usepackage[utf8]{inputenc}
\usepackage{amsmath,amssymb,graphicx,booktabs,array,placeins}
\usepackage{xurl,hyperref}
\usepackage[preprint]{icml2027}
\newcommand{\AtlasEntries}{11,688}
\newcommand{\AtlasPapers}{147,721}
\newcommand{\AtlasLinkedPapers}{31,307}
\newcommand{\AtlasCores}{7,646}
\newcommand{\AtlasFullAlgebras}{258}
\newcommand{\AtlasSemisimpleAlgebras}{185}

\newcommand{\AtlasFamilies}{1,209}
\newcommand{\AtlasPaperLinks}{62,595}

\newcommand{\AtlasMaxCore}{117}

\newcommand{\gSM}{\mathfrak{g}_{\mathrm{SM}}}
\newcommand{\gss}{\mathfrak{g}_{\mathrm{ss}}}
\newcommand{\su}{\mathfrak{su}}

\newcommand{\uone}{\mathfrak{u}(1)}

\icmltitlerunning{BSM Atlas: Forces and Matter Beyond the Standard Model}
\begin{document}
\twocolumn[
\icmltitle{BSM Atlas: Forces and Matter Beyond the Standard Model}
\begin{icmlauthorlist}
\icmlauthor{Davi Bastos Costa}{chi}
\icmlauthor{James Evans}{chi}
\icmlauthor{Chenhao Tan}{chi}
\end{icmlauthorlist}
\icmlaffiliation{chi}{Data Science Institute, University of Chicago, Chicago, USA}
\icmlcorrespondingauthor{Davi Bastos Costa}{davicosta@uchicago.edu}
\icmlkeywords{Beyond the Standard Model, Gauge Theories, Particle Physics Phenomenology, Knowledge Representation, AI for Science}
\vskip 0.3in
]
\printAffiliationsAndNotice{}
\begin{abstract}
Forces and matter are the defining ingredients of the Standard Model and serve as a starting point for classifying its extensions in the BSM Atlas: \mbox{\texttt{bsm-atlas.org}}. Each entry records a theory's gauge algebra, the Lorentz and gauge representations of its matter fields, and their multiplicities, together with references to the papers that study it. To build the atlas, we used AI agents to extract field inventories from all 146,066 papers whose primary arXiv category was \mbox{hep-ph} as of November 2026. The resulting catalogue contains \AtlasEntries{} distinct theories across \AtlasFullAlgebras{} gauge algebras. We find that scientific attention is highly concentrated with the ten most studied theories collectively appearing in two thirds of the \AtlasLinkedPapers{} linked papers. A keyword search of the linked papers' titles and abstracts associates 53.5\% of theories with at most one problem and 90.0\% with at most one mechanism. The common entry format makes the atlas easy to extend with further calculations; as examples, we derive perturbative anomaly equations and count renormalizable operators. Individual theories beyond the Standard Model (BSM) usually play a secondary role in particle physics, in part because we can write down far more of them than we have time to study in detail. With AI, it may become possible to systematically work out what each one predicts and compare whole families of theories with experiment. The prospect that AI could make charting the space of theories at scale both feasible and important motivates our atlas. We outline how the atlas could support AI-assisted BSM phenomenology, reinforcement learning in BSM theory space, simulation-based inference of forces and matter, and a benchmark for AI models.
\end{abstract}

\section{Introduction}
\label{sec:introduction}

\begin{figure*}[t]
\centering
\includegraphics[width=0.98\textwidth]{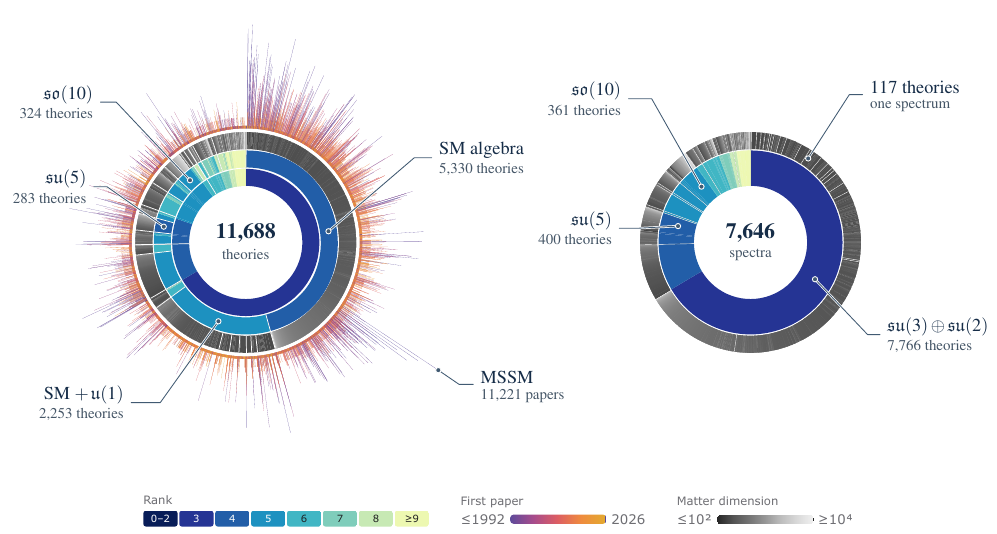}
\caption{Two views of the same \AtlasEntries{} theories. Arc angles are proportional to theory counts. \textbf{Left.} From the center out, the rings show \AtlasSemisimpleAlgebras{} semisimple algebras, \AtlasFullAlgebras{} full gauge algebras and 8,054 matter classes obtained by ignoring Abelian charges within each full algebra. Each spike represents one theory. Its color gives the year of its earliest linked paper and its length above a fixed base grows with the logarithm of the paper count. \textbf{Right.} Dropping all $\uone$ factors and their charges leaves \AtlasCores{} distinct \emph{spectra}. Two theories share a spectrum if the remaining gauge algebra, Lorentz and gauge representations of matter, and multiplicities coincide. The $\su(5)$ arc grows from 283 to 400 theories because it now includes Abelian extensions of $\su(5)$. The highlighted matter spectrum near one o'clock includes both a gauged $B-L$ theory and a gauged $L_\mu-L_\tau$ theory. Color encodes rank on the algebra rings and real representation dimension on the gray matter rings. The interactive map links each region to its theories and sources~\citep{BSMAtlasWebsite}.}
\label{fig:atlas-map}
\end{figure*}

Gauge symmetry and the representations of matter are the defining ingredients of the Standard Model (SM). Its gauge algebra,
\begin{equation}
  \gSM=\su(3)\oplus\su(2)\oplus\uone,
  \end{equation}
chiral matter content and three generations (Table~\ref{tab:sm}) form a striking structure whose origin remains unexplained. It can seem ungainly, even arbitrary, in its particulars, yet beautiful in its workings~\citep{MaldacenaBeauty}: gauge anomalies cancel exactly, and its dynamics span confinement, spontaneous symmetry breaking and weakly coupled scattering. In its minimal form, the renormalizable Lagrangian has just 19 free parameters, yet makes infinitely many predictions once their values are fixed, with remarkable agreement across a wide range of experiments. We take these same ingredients as a starting point for charting theories beyond the Standard Model (BSM). Each entry in the BSM Atlas gives the gauge algebra, the Lorentz and gauge representations of the matter fields, and their multiplicities, using a common notation. In the interactive atlas~\citep{BSMAtlasWebsite}, readers can explore the map in Figure~\ref{fig:atlas-map}, browse the matter spectra for a given gauge algebra and find the papers that study each one.

We use \emph{Forces} as an accessible name for the gauge algebras, and \emph{Matter} for the matter fields and their representations under those algebras.

We build the atlas from arXiv papers, expressing complete field inventories in common conventions and comparing them with existing entries. This first classification is broad. Papers with the same forces and matter share an entry even when they study different Lagrangians. Section~\ref{sec:lagrangians} outlines a finer classification. The linked papers supply the interactions and their physical context. The \textit{Problems} and \textit{Mechanisms} layers help navigate the catalogue through topic keywords in linked papers. A third layer, \textit{Authors}, identifies the earliest paper linked to each entry, as a proxy for who first proposed that field content. As AI systems begin to propose and study theories (Section~\ref{sec:ai-search}), we would like to keep the same record for their proposals.

In much of BSM phenomenology, individual theories play a secondary role. They serve to illustrate general \mbox{mechanisms}.\footnote{Of the 100 most cited hep-ph papers on INSPIRE, GPT-6.2 Sol classified 3 as proposing and studying a theory, 29 as concerning general mechanisms, and the remaining 68 as presenting tools for the particle physics community.} For this purpose, the simplest theory that exhibits a mechanism is usually the most convenient choice. It makes the essential ingredients easy to identify, and what we learn from it carries over to other theories. This way of doing physics makes sense when attention is limited. Writing down a theory can take a few lines; finding out what it predicts, and whether those predictions are already excluded, can take a paper. We can write down far more theories than we have time to understand in detail, so we focus on general mechanisms, which group theories into broader classes.

With AI, it may become possible to study in detail every theory we write down. A systematic search of this kind might reveal mechanisms that become apparent only in sufficiently complex extensions. More striking still would be a theory in which the ingredients needed to solve one problem turn out to solve the others as well, leaving so little freedom to arrange things by hand that we might wonder whether nature had made the same choice. The prospect that AI could make charting the space of theories at scale both feasible and important motivates our atlas.

We explore four applications of the atlas. An AI agent could propose theories and calculate their predictions (Section~\ref{sec:ai-search}). A second agent could use reinforcement learning to decide which theories to explore next (Section~\ref{sec:rl-search}). A classifier trained on simulations could infer gauge algebras and matter representations from observations (Section~\ref{sec:inference}). BSM Benchmark tests whether AI systems can reproduce calculations from the literature (Section~\ref{sec:benchmark}).

\section{Related Work}
\label{sec:related}

Several classifications of SM extensions start from a fixed fermion content. The Anomaly-free Atlas gives anomaly-free charge assignments under an extra $U(1)$ for the SM fermions with up to three additional right-handed neutrinos~\citep{AnomalyAtlas}. For the SM fermions and three singlet neutrinos, \citet{SemisimpleExtensions} classified the semisimple extensions of the SM gauge algebra that act on these fermions. With fixed matter content a complete classification is possible in these cases. In BSM Atlas both the gauge algebra and the matter content vary across the published theories.

Other catalogues preserve information that a field inventory alone cannot give. The High Energy Physics Model Database collects model files for calculating cross sections~\citep{HEPMDB}. DarkMatterFM-Registry uses language models to read dark-matter papers and build model cards. For a subset of the cards it also records which observations can test a model and which calculations connect the two~\citep{DarkMatterFMRegistry}. Our index groups papers with the same fields even when their names or interactions differ.

Once the fields are known, Sym2Int can list the interactions allowed by their symmetries~\citep{Sym2Int}, and FeynRules can turn a specified Lagrangian into Feynman rules for simulation~\citep{FeynRules}. Computations like these can also guide the choice of fields. Reinforcement learning has been used to vary the content of vector-like leptons under precision constraints~\citep{GraphBSMSearch} and to select symmetries and field representations for neutrino flavor models~\citep{AMBer}. An atlas of published structures gives such a search a way to ask which candidates have already been studied and what is known about them.

The ATLAS Collaboration used eight Run~2 searches for charginos and neutralinos to test the 19-parameter phenomenological minimal supersymmetric Standard Model (pMSSM)~\citep{ATLASpMSSM}. Its Run~1 scan tested 310,327 parameter points against 22 searches~\citep{ATLASpMSSMRun1}. SUSY-AI used the Run~1 results to predict from the parameters whether a new point would be excluded~\citep{SUSYAI}. These studies fix the particle content. Section~\ref{sec:inference} asks whether one can infer the gauge algebra and matter representations themselves from experimental data.

\section{The atlas}
\label{sec:atlas}

We describe what the atlas records, the conventions we use, and how we build and share the catalogue. We then present its \textit{Problems}, \textit{Mechanisms} and \textit{Authors} layers, its derived properties and a prospective finer classification by Lagrangian.

\subsection{Algebras and representations}
\label{sec:objects}

In the atlas, \emph{Forces} denotes the local gauge algebra and \emph{Matter} denotes the matter fields together with their Lorentz and gauge representations and multiplicities. We call a specification of forces and matter a \emph{theory}. Each entry records one such theory in four spacetime dimensions. We write its forces and matter as the pair $(\mathfrak g,\mathcal R)$, where
\begin{equation}
\begin{aligned}
\mathfrak g&=\bigoplus_a\mathfrak g_a\oplus\uone^{\oplus k},\quad
\mathcal R=\{(\ell_i,\rho_i,m_i)\}_i .
\end{aligned}
\label{eq:entry}
\end{equation}
The $\mathfrak g_a$ are compact simple Lie algebras. Each row of $\mathcal R$ gives a Lorentz representation $\ell_i$, a gauge representation $\rho_i$ with its field reality understood, and a multiplicity $m_i$. We use the algebra because we are agnostic about the global form of the gauge group. The representations constrain the possible quotients by the center~\citep{GlobalStructure}.

Table~\ref{tab:sm} gives our SM reference. Adding a field gives a new entry even if the gauge algebra stays the same. Papers that differ only in masses or couplings share an entry, even when those choices lead to very different low-energy physics. Consider the tree-level SM Higgs potential $V(H)=m^2 H^\dagger H+\lambda(H^\dagger H)^2$, with $\lambda>0$. For $m^2>0$ the minimum is at $H=0$, so the Higgs field leaves electroweak symmetry unbroken. For $m^2<0$ the Higgs acquires a nonzero vacuum expectation value, breaking electroweak symmetry to electromagnetism and giving mass to the $W$ and $Z$ bosons. At the level of forces and matter, these are two phases of the same theory. A finer classification could distinguish them within the SM entry (see also Section~\ref{sec:lagrangians}).

\begin{table}[H]
\caption{The Standard Model reference inventory. All fermions are left-handed, and the charge in the subscript is $q=6Y$.}
\label{tab:sm}
\centering
\small\setlength{\tabcolsep}{3.5pt}
\begin{tabular}{lccc}
\toprule
Field & Lorentz irrep & $(\su(3),\su(2))_q$ & Copies \\
\midrule
$Q$ & $(\tfrac12,0)$ & $(\mathbf3,\mathbf2)_{1}$ & 3 \\
$u^c$ & $(\tfrac12,0)$ & $(\overline{\mathbf3},\mathbf1)_{-4}$ & 3 \\
$d^c$ & $(\tfrac12,0)$ & $(\overline{\mathbf3},\mathbf1)_{2}$ & 3 \\
$L$ & $(\tfrac12,0)$ & $(\mathbf1,\mathbf2)_{-3}$ & 3 \\
$e^c$ & $(\tfrac12,0)$ & $(\mathbf1,\mathbf1)_{6}$ & 3 \\
$H$ & $(0,0)$ & $(\mathbf1,\mathbf2)_{3}$ & 1 \\
\bottomrule
\end{tabular}
\end{table}

The entry for the minimal supersymmetric Standard Model (MSSM) lists squarks as scalars and gauginos as Weyl fermions. With this field content, Lorentz and gauge symmetry allow 5,235 independent real coefficients in the renormalizable Lagrangian before field redefinitions (Eq.~\ref{eq:parameter-total}). The usual MSSM occupies a restricted subspace. It imposes $R$-parity and the supersymmetric relations among couplings, which fix the tree-level Higgs quartic couplings in terms of the electroweak gauge couplings. Only the standard soft terms may break supersymmetry explicitly. These are gaugino masses, scalar mass terms, scalar trilinear couplings and Higgs bilinear mixing~\citep{SUSYPrimer}. We considered describing supersymmetric entries in terms of chiral and vector supermultiplets, but using component fields gives us one notation for supersymmetric and nonsupersymmetric gauge theories.

\subsection{Conventions}
\label{sec:conventions}

We write the representations under the non-Abelian factors first and list the Abelian charges after a semicolon. In this notation, the quark doublet in Table~\ref{tab:sm} is $(\mathbf3,\mathbf2;1)$. A dimension alone can be ambiguous, so we store the exact highest weight in Bourbaki's Dynkin node order. For this row it is $([1,0],[1];1)$. The color antitriplet would have weight $[0,1]$. The website can display dimensions, Dynkin labels or, for the $A$ series, Young diagrams. Reordering gauge factors and carrying their representations along gives the same inventory. So does a common relabeling of a factor's Dynkin diagram applied to every field, for example exchanging triplet with antitriplet everywhere.

The Lorentz label $(j_L,j_R)$ gives $(0,0)$ for a scalar, $(\tfrac12,0)$ for a left-handed Weyl fermion and $(\tfrac12,\tfrac12)$ for a vector. We write each independent Weyl field as left-handed. Charge conjugating a right-handed field conjugates its gauge representation and reverses its Abelian charges. This accounts for the signs on $u^c$, $d^c$ and $e^c$ in the table. A Dirac fermion supplies two left-handed fields. The three copies of $Q$ count generations. For scalars the unit is an irreducible real gauge representation. A neutral complex singlet supplies two real singlets, while one Higgs doublet supplies a single real module of dimension four. The downloadable records can also give the spacetime symmetry and, for a super-Poincaré assignment, the number of supersymmetries.

We write the numerical Abelian charges as a matrix $Q$ with one row per matter representation and one column per generator~\citep{BatraDobrescuSpivak2006}. Once the matter rows are ordered, a standard basis is obtained by taking the reduced row-echelon form of $Q^{\mathsf T}$ over $\mathbb Q$ and transposing back. This gives the same matrix for any initial rational basis of the generators. In each nonzero column, clear denominators, divide by the greatest common divisor, and choose the sign so that the first charge of largest absolute value is positive~\citep{CostaDobrescuFox2019}. Keep all $k$ columns, including zeros for generators that act trivially on matter. For $k=1$, row reduction only rescales the charge column. For SM hypercharge the resulting integers are $q=6Y$, with $q(e^c)=+6$ (Table~\ref{tab:sm}).

Some papers give families of anomaly-free charge assignments~\citep{CostaDobrescuFox2020,Costa2020Um}. Whenever charges depend on free parameters, we record the family as one entry,
\begin{equation}
q_{i\alpha}=p_{i\alpha}(\mathbf z),\qquad
\mathbf z\in\mathbb Z^r,\quad C(\mathbf z),
\label{eq:family}
\end{equation}
with integer polynomials $p_{i\alpha}$ and the source's constraints $C$. We standardize parameter names and expand the polynomials. For families with matching constraints we test whether a single constant change of generators relates the charge polynomials coefficient by coefficient. Substituting allowed integer values for $\mathbf z$ gives one numerical charge assignment, to which we apply the matrix convention above. Families with differently written constraints can remain distinct.

Within an algebra, the site orders spectra by the real dimension of their Lorentz and gauge representations, including multiplicities. A left-handed Weyl field in a gauge representation of complex dimension $d$ supplies $4d$ real field components. The SM fermions give 180 components by this count and the Higgs gives four. Adding a neutral scalar increases the dimension from 184 to 185 for a real scalar and to 186 for a complex scalar. This is a count of field components before equations of motion are imposed.

\subsection{Sources, construction and access}
\label{sec:construction}

Our November 2026 arXiv snapshot included 146,066 papers with \mbox{hep-ph} as their primary category. We assigned GPT-6 Luna agents to extract field inventories from each paper's text, equations and tables. A paper may specify several inventories or none. We record the paper version and, when available, the section, equation or table defining the fields.

The first pass required a complete inventory, given explicitly or by reference to a known spectrum such as the SM (Table~\ref{tab:sm}). A second pass allowed limited completions. For example, if a paper specifies the SM fermions' charges under a new $\uone$ but omits the Higgs charge, we can leave $q_H$ free. We record any assumptions on the link between the paper and the theory. Of the \AtlasPaperLinks{} links, 56,664 required no assumptions and 5,931 required at least one.

Code validated the representations, normalized the inventories and merged equivalent assignments. GPT-6.1 Terra independently read the papers for which Luna found inventories and a sample of the rest. GPT-6.2 Sol reviewed 9,547 disputed papers under the same rules. We adopted its 9,349 definitive decisions.

The website and its JSON, CSV and SQLite downloads share one catalogue~\citep{BSMAtlasWebsite}. The census and figures use the 15 December 2026 release~\citep{BSMAtlasCensusRelease}. The repository provides the extraction instructions, conventions, topic dictionary and census inputs.

\subsection{Problems, Mechanisms and Authors}
\label{sec:layers}

We index the linked papers by the 13 problems and 31 mechanisms listed in Appendix~\ref{app:topics}. Each topic has a list of phrases and aliases. Neutrino masses, for example, are a problem in the index, and the type-I seesaw is one of its mechanisms. Of the \AtlasLinkedPapers{} linked papers, 29,809 had both a title and an abstract for the version we indexed. We search these fields separately, using whichever are available. We match whole words or phrases, allowing specified spelling and punctuation variants. For example, the spellings \emph{type-I seesaw} and \emph{type I see-saw} lead to the same mechanism. Every entry associated with the paper then inherits the topic. We count a paper once per topic, however many times a phrase occurs. The website lists the papers that supplied each link.

We credit each entry to the authors of its earliest linked paper. If we identify an earlier source for the same inventory, we update the attribution. Ernest Ma is credited with the most entries (304), followed by K.~S.~Babu (181) and Hiroshi Okada (160)~\citep{BSMAtlasCensusRelease}. Separately, the atlas can record who proposed, added or reviewed an entry, including an AI system. If a theory in the atlas turns out to describe nature, we would like to be able to trace its proposal and establish whether it came from a human or an AI.

\subsection{Derived properties}
\label{sec:derived-properties}

Once the forces and matter are specified, several properties of the theory follow by direct calculation. As a first illustration, we derived the conditions for perturbative anomaly cancellation and counted the independent coefficients in the most general renormalizable Lagrangian. We display the available results under \textit{Properties} for each entry.

\paragraph{Perturbative gauge anomalies.}
In four dimensions we sum over left-handed Weyl fermions $i$ with multiplicity $m_i$, representation $R_{ia}$ under simple factor $a$, and charge $q_{i\alpha}$ under Abelian factor $\alpha$. Their non-Abelian dimensions, including and excluding factor $a$, are $D_i=\prod_b\dim R_{ib}$ and $D_i^{(a)}=\prod_{b\ne a}\dim R_{ib}$. Cancellation requires~\citep{BilalAnomalies}
\begin{align}
\mathcal A_{\mathfrak g_a^3}
 &=\sum_i m_i D_i^{(a)} A_a(R_{ia})=0,\nonumber\\
\mathcal A_{\mathfrak g_a^2\uone_\alpha}
 &=\sum_i m_i D_i^{(a)}\,2T_a(R_{ia})q_{i\alpha}=0,\nonumber\\
\mathcal A_{\alpha\beta\gamma}
 &=\sum_i m_i D_i q_{i\alpha}q_{i\beta}q_{i\gamma}=0,\nonumber\\
\mathcal A_{\mathrm{grav}^2\uone_\alpha}
 &=\sum_i m_i D_i q_{i\alpha}=0 .
\label{eq:anomalies}
\end{align}
For one generation of quark and lepton doublets in Table~\ref{tab:sm}, the second equation gives
\begin{equation}
 \mathcal A_{\su(2)^2\uone}=3(+1)+1(-3)=0.
\end{equation}
The factor of three is the spectator dimension $D_i^{(a)}$ of the color triplet. For the cubic hypercharge anomaly, every Weyl component counts, giving $6(1)^3+3(-4)^3+3(2)^3+2(-3)^3+(6)^3=0$. Both cancellations already occur within one generation. The Higgs contributes to neither.

The Abelian indices in Eq.~\eqref{eq:anomalies} may coincide. We normalize the cubic index $A_a$ to one on the $\su(N)$ fundamental for $N\geq3$, and set it to zero for algebras without a cubic invariant. The quadratic index has $2T_a=1$ on an $\su(N)$ fundamental. We sum with exact arithmetic, including any gauginos in the inventory. For a symbolic charge family, the same sums give polynomial equations that must vanish together within the stated domain. The atlas reports vanishing perturbative anomaly coefficients for 10,700 theories and nonzero coefficients for 652. It records unresolved cancellation conditions for 259 theories and classifies 77 as outside the scope of the calculation.

\paragraph{Renormalizable operators.}
The atlas counts independent real coefficients in the most general renormalizable Lagrangian for the recorded scalar and Weyl fields in four dimensions, with local gauge symmetry and canonically normalized matter kinetic terms. A complex coupling supplies two real coefficients. The count is made before field redefinitions. For the minimal SM it gives 61 real coefficients, corresponding to 19 physical parameters.

Let $S$ be the complexification of the real scalar representation, $F$ the sum of the left-handed Weyl representations, and $\nu(V)$ the number of gauge singlets in $V$, including the condition of zero Abelian charge. Both $S$ and $F$ include all copies of each field. Then
\begin{equation}
\begin{aligned}
N_V&=\sum_{d=1}^{4}\nu(\operatorname{Sym}^{d}S),\\
N_M&=\nu(\operatorname{Sym}^{2}F),\\
N_Y&=\nu(S\otimes\operatorname{Sym}^{2}F).
\end{aligned}
\label{eq:parameter-singlets}
\end{equation}
Here $N_V$ counts real scalar potential terms, and $N_M$ and $N_Y$ count complex mass and Yukawa terms. The antisymmetric spinor contraction and fermion statistics together give the symmetric square of $F$. With $s$ simple factors and $k$ Abelian factors the total is
\begin{equation}
N_{\mathrm{ops}}=N_V+2N_M+2N_Y+2s+\frac{k(k+1)}{2}.
\label{eq:parameter-total}
\end{equation}
Each simple factor contributes a gauge kinetic term and a theta term. The last term includes Abelian kinetic mixing. We omit gravity, vacuum energy and Abelian theta terms.

\begin{table}[htb]
\caption{Total number of independent real coefficients in the renormalizable Lagrangian for the SM and three extensions with the same gauge algebra.}
\label{tab:operator-examples}
\centering\small
\begin{tabular}{lrr}
\toprule
Field inventory & $N_{\mathrm{ops}}$  \\
\midrule
SM reference & 61 \\
SM $+$ one real singlet scalar & 67  \\
SM $+$ three sterile Weyl fermions & 91  \\
SM $+$ a second Higgs doublet & 127  \\
\bottomrule
\end{tabular}
\end{table}

For the three sterile Weyl fermions in Table~\ref{tab:operator-examples}, the symmetric mass matrix has six complex entries and the Yukawa matrix coupling them to the three lepton doublets has nine. Together they add $2(6+9)=30$ real coefficients before field redefinitions. The atlas gives numerical counts for 8,367 theories. Counts can vary with the charges in symbolic families, and some numerical spectra exceed the scope or size of the calculation.

\subsection{A finer classification by Lagrangian}
\label{sec:lagrangians}

We view the present classification by forces and matter as a starting point. In a future version of the atlas, we plan to group papers within each entry by the Lagrangians they study. For each paper, we will either list the operators the authors consider or record the symmetries they impose on the fields and any terms that explicitly break those symmetries.

\section{The landscape of BSM theories}
\label{sec:results}

We describe how BSM theories are distributed across gauge algebras and matter spectra. We then examine how much attention each theory has received and which problems and mechanisms appear in the papers that study it.

\subsection{The structure of theory space}
\label{sec:views}

The atlas contains \AtlasEntries{} theories across \AtlasFullAlgebras{} gauge algebras, counting each of the \AtlasFamilies{} families with free Abelian charges once. Of these theories, 5,330 have the SM gauge algebra and another 2,253 extend it by a single $\uone$. Together these two algebras account for nearly two thirds of the catalogue.

To isolate the role of Abelian symmetries, we drop all $\uone$ factors, including hypercharge, and restrict each matter representation to the semisimple algebra
\begin{equation}
\gss=[\mathfrak g,\mathfrak g]=\bigoplus_a\mathfrak g_a.
\end{equation}
We retain the Lorentz representations and combine identical rows, adding their multiplicities. A complex scalar charged only under $\uone$, for example, becomes two real singlets. The number of real field components stays the same.

\begin{table}[htb]
\caption{How many distinct matter spectra remain after dropping Abelian factors? We group theories by the semisimple part of their gauge algebra. The last column gives the percentage decrease in each row.}
\label{tab:census}
\centering\small
\setlength{\tabcolsep}{4pt}
\begin{tabular}{lrrr}
\toprule
$\gss$ & Full theories & Spectra on $\gss$ & Decrease \\
\midrule
$\su(3)\oplus\su(2)$ & 7,766 & 4,111 & 47.1\% \\
All others & 3,922 & 3,535 & 9.9\% \\
\midrule
Total & \AtlasEntries & \AtlasCores & 34.6\% \\
\bottomrule
\end{tabular}
\end{table}

The right panel of Figure~\ref{fig:atlas-map} shows the resulting \AtlasCores{} spectra across \AtlasSemisimpleAlgebras{} semisimple algebras. Dropping the Abelian factors cuts the number of distinct spectra nearly in half for $\su(3)\oplus\su(2)$, compared with just 9.9\% for all other semisimple algebras combined (Table~\ref{tab:census}). The SM semisimple algebra thus accounts for 90.4\% of the overall reduction.

For example, adding a vector-like quark doublet to the SM with hypercharge $-5/6$, $1/6$ or $7/6$ gives three theories with the same non-Abelian spectrum~\citep{VLQ}. Theories with the same non-Abelian spectrum can even differ in the number of gauge bosons. The largest such group contains \AtlasMaxCore{} theories with between one and four Abelian factors. Among them are a minimal gauged $B-L$ theory and a theory that gauges $L_\mu-L_\tau$ and breaks it with a scalar singlet.

\begin{figure*}[t]
\centering
\includegraphics[width=\textwidth]{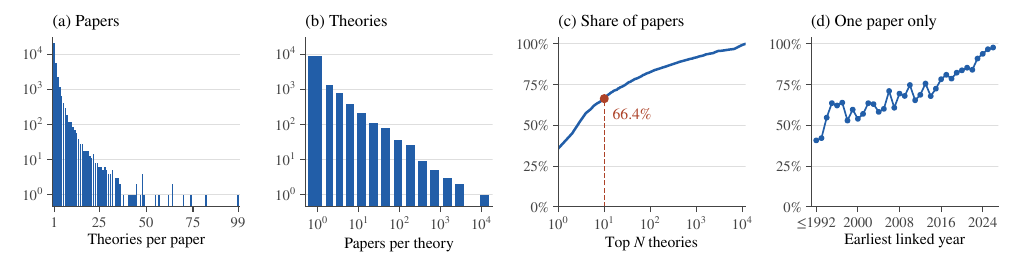}
\caption{The distribution of the BSM literature. \textbf{(a)} Number of theories linked to each paper. \textbf{(b)} Number of papers linked to each theory, in bins of $1$, $2$, $3$--$4$, $5$--$8$, and so on. \textbf{(c)} Fraction of the \AtlasLinkedPapers{} linked papers associated with at least one of the top $N$ theories ranked by paper count. We count each paper once and break ties in catalogue order. \textbf{(d)} Fraction of theories with a single linked paper, grouped by the year of their earliest linked paper. The first point pools all years through 1992. Each subsequent point represents one year.}
\label{fig:catalogue-statistics}
\end{figure*}

\subsection{The distribution of scientific attention}
\label{sec:statistics}

Of the \AtlasPapers{} papers in the bibliography, \AtlasLinkedPapers{} are linked to at least one theory, giving \AtlasPaperLinks{} paper--theory associations. We use the number of linked papers as a measure of the attention each field inventory has received, even when the papers study different interactions.

\begin{table}[htb]
\caption{The ten theories with the most linked papers. All have the SM gauge algebra. A paper may contribute to several rows.}
\label{tab:most-studied}
\centering\small
\setlength{\tabcolsep}{3pt}
\begin{tabular*}{\columnwidth}{@{\extracolsep{\fill}}rlr@{}}
\toprule
Rank & Field content & Linked papers \\
\midrule
1 & MSSM & 11,221 \\
2 & Two-Higgs-doublet model & 3,863 \\
3 & SM + one real singlet scalar & 2,748 \\
4 & SM + three singlet Weyl fermions & 1,909 \\
5 & NMSSM & 1,841 \\
6 & SM + one complex singlet scalar & 1,262 \\
7 & SM + two singlet Weyl fermions & 967 \\
8 & MSSM + three singlet chiral multiplets & 857 \\
9 & SM + one singlet Weyl fermion & 775 \\
10 & SM + one complex scalar $(\mathbf{1},\mathbf{3})_{6}$ & 729 \\
\bottomrule
\end{tabular*}
\end{table}

The ten most frequently studied theories (Table~\ref{tab:most-studied}) collectively appear in 20,799 distinct papers, or 66.4\% of the linked literature (Figure~\ref{fig:catalogue-statistics}c). The MSSM alone has 11,221 linked papers. At the other extreme, 8,729 theories (74.7\%) have a single linked paper (Figure~\ref{fig:catalogue-statistics}b). Together these theories appear in just 3,734 distinct papers.

Most linked papers (64.5\%) cover a single theory (Figure~\ref{fig:catalogue-statistics}a). Yet the theories that appear only once tend to occur in papers that study several alternatives. For each of these 8,729 theories, we count the total number of theories linked to its sole paper. The median is six. In 7,803 cases (89.4\%) the paper covers at least two theories, and in 3,024 (34.6\%) it covers at least ten.

For example, \citet{BhattacherjeeVectorLikeUnification} study gauge coupling unification with vector-like fermions. The atlas links 99 distinct field inventories to this paper, 78 of which have no other linked paper. A single study of a mechanism can thus account for dozens of theories in the atlas.

How much of this pattern reflects the age of the theories? Recent proposals have had less time to attract further work (Figure~\ref{fig:catalogue-statistics}d). Yet even among the 1,510 theories whose earliest linked paper appeared by 2000, 839 (55.6\%) have only one. The pattern also survives a coarser classification. Pooling the papers for each semisimple spectrum leaves 5,344 of the \AtlasCores{} spectra (69.9\%) with a single linked paper.

These observations are consistent with the argument in Section~\ref{sec:introduction}. A mechanism can motivate many field assignments, few of which recur widely in the literature. Paper counts tell us little about the depth of individual studies. A single paper can contain a detailed phenomenological analysis, and incomplete coverage or extraction errors can inflate the fraction of theories with only one linked paper.

\subsection{Problems and mechanisms}
\label{sec:topics-results}

\begin{figure}[htb]
\centering
\includegraphics[width=\columnwidth]{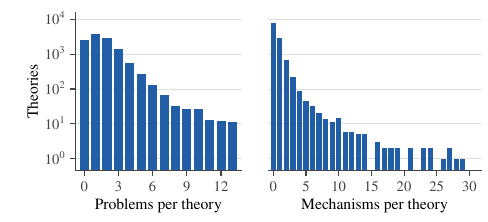}
\caption{Each panel counts all \AtlasEntries{} theories. The bars at zero count theories whose linked titles and abstracts contain no matching keywords for the indexed problems (2,469 theories) or mechanisms (7,603 theories).}
\label{fig:topic-counts}
\end{figure}

To gauge the breadth of research on each theory, we count the distinct problems and mechanisms mentioned in the titles and abstracts of its linked papers (Figure~\ref{fig:topic-counts}). Of all \AtlasEntries{} theories, 6,254 (53.5\%) match at most one problem and 10,517 (90.0\%) match at most one mechanism. The difference largely reflects how often we find no match at all.

We next focus on three of the 13 problems in our index (Appendix~\ref{app:topics}). These are neutrino masses, dark matter and the matter--antimatter asymmetry. Across the full atlas, 9,382 theories (80.3\%) match at most one of these three problems. The literature on 667 theories (5.7\%) mentions all three, sometimes in separate papers. For 505 theories (4.3\%), at least one paper mentions all three together. A paper can mention all three without offering a common solution.

\section{Prospective applications}
\label{sec:applications}

We describe four prospective AI applications of the atlas.

\subsection{BSM phenomenology with AI}
\label{sec:ai-search}

An AI agent could propose extensions of the SM and work out their phenomenology. Group theory offers one starting point. Given an embedding of $\gSM$ in a larger simple algebra, the agent could seek anomaly-free sets of fermion representations that yield the three SM families, then identify scalar fields whose vacuum expectation values break the larger symmetry down to $\gSM$.

To assess novelty, the agent would check whether the proposed gauge algebra and matter content already appear together in the atlas. For each new theory, it could derive the allowed interactions and compare its predictions with experiment. We could then add the theory to the atlas, crediting the agent and recording its assumptions and predictions. 

We hope that by proposing and studying theories at scale, AI can take us into unexplored regions of theory space and perhaps teach us something new about nature.

\subsection{Reinforcement learning in theory space}
\label{sec:rl-search}

Can an agent learn which theory to study next? We could formulate the search as a reinforcement learning problem with states $(s,\theta)$. Here $s=(\mathfrak g,\mathcal R)$ specifies the gauge algebra and matter content, and $\theta$ specifies the interactions, masses, couplings and choice of vacuum. The search agent could vary $\theta$ or change the gauge algebra or matter fields and choose a point in the new parameter space. The agent from Section~\ref{sec:ai-search} would calculate the observables at that point. For a fixed set of measurements $D$, the environment could return the joint log likelihood as the reward signal
\begin{equation}
r(s,\theta)=\log p(D\mid s,\theta).
\label{eq:search-reward}
\end{equation}

With only null searches in $D$, the agent could often earn a high reward by making new particles too heavy to detect. Suppose $D$ includes both the observed dark matter abundance and limits from direct detection. The coupling that gives the right abundance might also predict a scattering rate that experiments have excluded. From such feedback the agent could learn when to explore other parameter values and when to change the field content.

\subsection{Simulation-based inference of forces and matter}
\label{sec:inference}

We can also start from the measurements and infer which theories could have produced them. Small deviations from the SM in several channels may be informative together even when each is consistent with the SM on its own.

Consider two rates, one measured slightly above the SM prediction and the other slightly below. Each measurement alone might be compatible with a wide range of theories. In one theory, however, increasing a coupling might raise both rates, while in another it might raise the first and lower the second. The two measurements together could then favor one theory, depending on the size of the shifts and the uncertainties the measurements share. Global fits already use complementary measurements of Higgs, diboson and top-quark processes to constrain effective interactions~\citep{SMEFiTCombined}.

Neural networks trained on simulated collisions can estimate likelihood ratios between parameter choices within an effective field theory~\citep{LikelihoodML}. With the atlas we could also vary the field content. For each theory $s$, we would sample parameter points $\theta$ and simulate a dataset $D$ at each point, using the same $\theta$ across all channels. A classifier trained on these simulations would learn to infer the theory from the measurements,
\begin{equation}
 D\longmapsto p_\varphi(s\mid D),
 \label{eq:inference-classifier}
\end{equation}
where $p_\varphi(s\mid D)$ is the learned probability distribution over atlas entries given the data. These probabilities depend on how we sample both the entries and their parameters in the simulations.

Several entries may remain plausible even with precise data. Adding a heavy field, for example, changes the entry while its effects may be too small to measure at the energies we can probe. By simulating proposed measurements at their projected precision, we could systematically identify which one is expected to narrow the space of viable theories the most.

\subsection{BSM Benchmark}
\label{sec:benchmark}

BSM Benchmark tests whether an AI system can reproduce a published result given a specified set of fields. Each question starts from an atlas entry and one of its linked papers. It gives the fields and the physical assumptions needed for one calculation, using our conventions. The solver is asked for a definite result, often a number. A worked solution is checked against the source paper~\citep{BSMBenchmark}.

The first public report gives provisional results for ten AI systems on 200 questions. Each system answered the same questions with all tools available, with web search disabled and with all tools disabled. Comparing scores across these conditions shows how access to web search and other tools affects performance. Even without tools, a solver may recall a published result from training. The project publishes aggregate scores and keeps the questions and worked solutions private.

\section{Conclusions}

We have catalogued the gauge algebras and matter representations of published BSM theories. A physicist considering an extension can use its field content to find earlier work on the same inventory, compare it with a different assignment of charges, or identify papers that use the same fields to address a different problem. The common conventions permit these comparisons even when the sources use different names for the fields.

The history of particle physics has produced a remarkable diversity of proposals for physics beyond the Standard Model. Yet our ability to propose theories has long exceeded our ability to understand their consequences. Artificial intelligence may narrow this gap. If it becomes possible to systematically derive and test the predictions of large families of theories, the organization of theory space itself becomes a scientific problem. BSM Atlas is a first attempt to provide the infrastructure for a systematic exploration of theory space.

\clearpage
\section*{Acknowledgments}

We thank Patrick Fox, Liantao Wang and David Miller for helpful discussions. D.B.C. acknowledges support from the Eric and Wendy Schmidt AI in Science Postdoctoral Fellowship, a Program of Schmidt Sciences. 

\section*{Impact Statement}

BSM Atlas brings published proposals for physics beyond the Standard Model into one place and describes them in a common language of forces and matter. This gives researchers a shared starting point for further work, from comparing theories to carrying out the same calculation across many of them. A physicist proposing a theory can also find earlier papers that studied the same field content under a different name and build on their results. As AI systems begin to propose theories at scale, having a common basis and tracing these earlier contributions might become especially relevant.

\section*{AI Disclosure Statement}

We used AI agents to extract field inventories from arXiv papers. We also used AI to help write analysis and plotting code and to draft and revise the manuscript.

\bibliographystyle{icml2027}
\bibliography{references}
\onecolumn
\appendix
\section{Problems and mechanisms in the atlas}
\label{app:topics}

Here we list the 13 problems and 31 mechanisms used to index the BSM literature in the atlas, grouped as they appear on the website. As described in Section~\ref{sec:layers}, we associate an entry with a topic when the title or abstract of one of its linked papers contains a phrase for that topic.

\subsection*{Problems}
\noindent\begin{tabular*}{\textwidth}{@{}p{0.48\textwidth}@{\extracolsep{\fill}}p{0.48\textwidth}@{}}
\textit{Empirical incompleteness}\par
Neutrino masses\par
Dark matter\par
Matter--antimatter asymmetry\par
&
\textit{Theoretical consistency and scope}\par
Quantum gravity\par
Ultraviolet completion\par
\tabularnewline\addlinespace[0.8em]
\textit{Naturalness problems}\par
Higgs hierarchy\par
Strong CP\par
Cosmological constant\par
&
\textit{Structural and explanatory puzzles}\par
Gauge structure\par
Matter representations\par
Three generations\par
Flavor patterns\par
Unification\par
\tabularnewline
\end{tabular*}

\subsection*{Mechanisms}
\noindent\begin{tabular*}{\textwidth}{@{}p{0.48\textwidth}@{\extracolsep{\fill}}p{0.48\textwidth}@{}}
\textit{Symmetry breaking and mass generation}\par
Higgs / BEH mechanism\par
Coleman--Weinberg mechanism\par
Dynamical symmetry breaking\par
Stückelberg mechanism\par
&
\textit{Neutrino mass generation}\par
Type-I seesaw\par
Type-II seesaw\par
Type-III seesaw\par
Inverse seesaw\par
Linear seesaw\par
Radiative neutrino mass\par
\tabularnewline\addlinespace[0.8em]
\textit{Flavor, mixing, and CP}\par
GIM mechanism\par
Kobayashi--Maskawa mechanism\par
Froggatt--Nielsen mechanism\par
MSW mechanism\par
Peccei--Quinn mechanism\par
Nelson--Barr mechanism\par
&
\textit{Baryogenesis}\par
Leptogenesis\par
Electroweak baryogenesis\par
Affleck--Dine mechanism\par
GUT baryogenesis\par
ARS mechanism\par
\tabularnewline\addlinespace[0.8em]
\textit{Dark matter production}\par
Freeze-out\par
Freeze-in\par
Misalignment mechanism\par
Coannihilation\par
Asymmetric dark matter\par
&
\textit{Hierarchy and scale generation}\par
Dimensional transmutation\par
Little Higgs / collective symmetry breaking\par
Twin Higgs\par
Relaxion mechanism\par
Giudice--Masiero mechanism\par
\tabularnewline
\end{tabular*}

\end{document}